%% file: main.tex
\documentclass[11pt,letterpaper]{article}

\usepackage[margin=1in]{geometry}

\author{}

\title{A Space Separation for Single-Pass DFS Trees \\
in Insertion-Only and Turnstile Streams}

\author{Tsun-Ming Cheung\thanks{National Tsing Hua University} \and Meng-Tsung Tsai\thanks{Academia Sinica} \and Tzu-Chiao Yen\thanks{National Taiwan University}}
\date{}

\input{packages}
\input{commands}

\begin{document}

\maketitle

\begin{abstract}
We establish a separation between insertion-only and turnstile streams for constructing a depth-first search (DFS) tree of an $n$-vertex undirected graph in a single pass. In insertion-only streams, a deterministic algorithm uses $O(n^{3/2}\log n)$ bits, whereas in turnstile streams, $\Omega(n^2)$ bits are necessary even for randomized algorithms with sufficiently small constant error. The upper bound uses a tight extremal bound for ladders whose length grows with $n$. The lower bound follows from a reduction from approximating minimum vertex cover. 
\end{abstract}

\input{intro}

\input{algo}

\input{Tzu_Chiao_ver_2}

\input{lower}



\clearpage

\begingroup
\RenewCommandCopy{\emph}{\originalemph}
\bibliographystyle{plainnat}
\bibliography{ref}
\endgroup

\end{document}

%% file: packages.tex
\usepackage{graphicx} 
\usepackage{geometry} 
\usepackage{amssymb}
\usepackage{amsmath}
\usepackage[amsmath,amsthm,thmmarks,hyperref]{ntheorem}
\usepackage{indentfirst}
\usepackage{subcaption}
\theoremstyle{break}
\usepackage{complexity}
\usepackage{algorithm2e}
\usepackage{tikz}
\usetikzlibrary{automata, positioning, arrows.meta}
\usepackage{mathtools}
\usepackage{enumitem}
\usepackage[authoryear,round]{natbib}
\usepackage[colorlinks=true,citecolor=blue]{hyperref}
\usepackage[capitalise]{cleveref}
\usepackage{aliascnt}
\usepackage{booktabs}
\usepackage{todonotes}

%% file: commands.tex
\theorembodyfont{\normalfont}
\newtheorem{theorem}{Theorem}[section]

\newcommand{\newsharedtheorem}[2]{%
    \newaliascnt{#1}{theorem}%
    \newtheorem{#1}[#1]{#2}%
    \aliascntresetthe{#1}%
}

\newsharedtheorem{corollary}{Corollary}
\newsharedtheorem{lemma}{Lemma}
\newsharedtheorem{conjecture}{Conjecture}
\newsharedtheorem{definition}{Definition}
\newsharedtheorem{observation}{Observation}
\newsharedtheorem{claim}{Claim}
\newsharedtheorem{remark}{Remark}

\theoremstyle{nonumberplain}
\theoremheaderfont{\itshape}
\theoremseparator{: \, \newline}
\theoremsymbol{\ensuremath\square}
\DeclareMathOperator{\e}{e}

\DeclareMathOperator{\ex}{ex}

\NewCommandCopy{\originalemph}{\emph}
\DeclareRobustCommand{\emph}[1]{\textbf{\textit{#1}}}

%% file: intro.tex
\section{Introduction}\label{sec:intro}

Many graph algorithms begin by constructing a spanning tree. For some algorithms, any spanning tree suffices; others require a breadth-first search (BFS) tree or a depth-first search (DFS) tree. All three construction problems arose in early work on variants of the graph streaming model~\cite{Muthukrishnan03,FeigenbaumKMSZ03,AggarwalDRR04}.

In this work, we consider two standard streaming models. In both models, the graph is initially empty on a fixed set of $n$ vertices, and the algorithm is given $n$ before the stream begins. An \emph{insertion-only} stream consists of edge insertions in an arbitrary order, whereas a \emph{turnstile} stream allows arbitrarily interleaved edge insertions and deletions. We require that each insertion adds an edge not currently present and each deletion removes an edge currently present.
In both models, we assume that the final graph is connected. The algorithm makes a single pass over the stream, processes the updates in the arrival order, and outputs a DFS tree of the final graph at the end of the pass. A \emph{DFS tree} of an undirected graph $G$ is a rooted spanning tree of $G$ such that for every non-tree edge, one endpoint is an ancestor of the other.

An arbitrary spanning tree can be constructed in a single pass over an insertion-only stream using $O(n\log n)$ bits~\cite{FeigenbaumKMSZ04}. This bound is optimal even for randomized algorithms~\cite{SunW15}. In turnstile streams, which allow edge insertions and deletions of existing edges, the space complexity of single-pass spanning-tree construction is $\Theta(n\log^3 n)$ bits for randomized algorithms with constant error~\cite{AhnGM12,NelsonY19}.

In contrast, constructing a BFS tree in a single pass requires $\Omega(n^2)$ bits even in insertion-only streams~\cite{FeigenbaumKMSZ03}. The bound also holds for randomized algorithms~\cite{GuhaMT15}. Since insertion-only streams are a special case of turnstile streams, the same lower bound applies in the turnstile model.

The open status of efficient DFS tree construction for undirected graphs in the semi-streaming model has been reiterated in the literature~\cite{FarachColtonHLT15,KhanM19,ChangFHST20}. \cite{KhanM19} gave an $O(n/\operatorname{polylog} n)$-pass algorithm for insertion-only streams, and \cite{ChangFHST20} improved the pass bound to $\widetilde{O}(\sqrt{n})$ in both insertion-only and turnstile streams. In this paper, we establish a square-root separation, up to a logarithmic factor, between the space complexities of single-pass DFS tree construction in the two models: $O(n^{3/2}\log n)$ bits suffice in insertion-only streams, whereas $\Omega(n^2)$ bits are necessary in turnstile streams. 


\begin{theorem}\label{thm:main}
Let $G$ be a connected simple undirected graph on $n$ vertices.
\begin{enumerate}
    \item In the insertion-only model, a deterministic single-pass algorithm constructs a DFS tree of $G$ using $O(n^{3/2}\log n)$ bits of space.
    \item In the turnstile model, every randomized single-pass algorithm that constructs a DFS tree of $G$ with probability at least $399/400$ on every valid input stream requires $\Omega(n^2)$ bits of space in the worst case.
\end{enumerate}
\end{theorem}

\subsection{Technical Overview}

\paragraph{Ladder-peeling Algorithm.}
Our DFS algorithm starts from a natural approach to breaking the quadratic space barrier: we aim to identify and maintain as many structurally suitable components as possible, retain only a sparse skeleton of each component, and discard the remaining internal edges. A natural candidate is a sufficiently dense subgraph containing a Hamiltonian cycle, which allows the DFS to traverse the entire component along a spanning path regardless of its entry vertex.

The first challenge in realizing this approach is to handle the inter-component edges, as there may still be $\Omega(n^2)$ edges between different components. We therefore seek a stronger structural property of the components that allows us to sparsify these edges as well.

If the DFS traversal order within a component were fixed, an efficient approach would be to retain only the edge to the last neighbor along the traversal order for each external vertex $v$ adjacent to the component. Since the entry vertex is unknown during the stream, we seek components whose structural properties allow us to identify and retain a small set of bridging edges that suffices for the DFS computation regardless of how the component is entered.

\emph{Ladder graphs} possess precisely the desired properties.
The ladder $L_k$ with $k$ rungs consists of two vertex-disjoint
paths $(x_1,\dots,x_k)$ and $(y_1,\dots,y_k)$ (which we call the \emph{$x$-rail} and the \emph{$y$-rail} respectively ), together with the rung edges $x_iy_i$ for $1\le i\le k$ (which we also refer to as the $i$-th \emph{rung}).
A ladder graph can be represented as a Cartesian product: $L_k=P_2\square P_k$, where $P_\ell$ is the path on $\ell$ vertices for any $\ell\in \mathbb{N}$, and $\square$ denotes the Cartesian product.

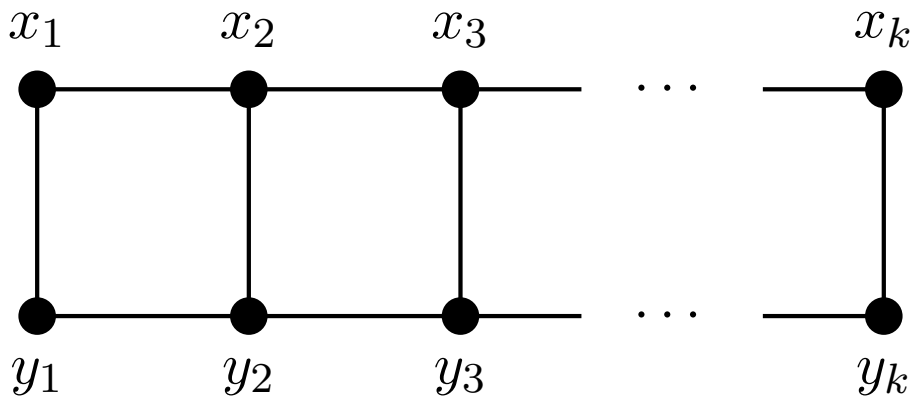
\begin{figure}[ht]
    \centering
    \begin{tikzpicture}[
        vertex/.style={circle, fill=black, inner sep=2.5pt},
        every path/.style={thick}
    ]
        \foreach \y in {0,1.5} {
            \draw (0,\y) -- (3.6,\y);
            \draw (4.8,\y) -- (5.6,\y);
            \node at (4.2,\y) {$\cdots$};
        }

        \foreach \i/\x in {1/0,2/1.4,3/2.8,k/5.6} {
            \draw (\x,0) -- (\x,1.5);
            \node[vertex,label=above:{$x_{\i}$}] at (\x,1.5) {};
            \node[vertex,label=below:{$y_{\i}$}] at (\x,0) {};
        }
    \end{tikzpicture}
    \caption{The ladder $L_k=P_2\square P_k$.}
    \label{fig:ladder}
\end{figure}

The structure of ladder graphs allows us to construct a well-structured family of DFS traversals accommodating all possible entry vertices. In particular, in \cref{lem:ladder_corner}, we show that retaining at most two bridging edges per external vertex suffices to continue the DFS traversal once leaving the ladder component, regardless of its entry vertex. 
This structural property of ladder graphs motivates our peeling algorithm: maintain all edges of the residual graph until a ladder is found, retain all edges disjoint from the ladder, store the ladder together with at most two bridging edges per external vertex, and discard all other edges incident to the ladder.
By choosing to extract ladders of length $k$, we show in \cref{lem:space-complexity} that this approach yields an algorithm with space complexity $O(n^2/k+\ex(n,L_k))$ words, 
where the \emph{extremal number} $\ex(n,F)$ denotes the maximum number of edges in an $n$-vertex simple graph containing no copy of a graph $F$ as a subgraph.
Improving the space bound thus hinges on bounding the extremal number of a sufficiently long ladder.

\paragraph{Extremal Number of Ladder Graphs.}
Since ladder graphs are bipartite, the classical extremal graph theory result of Erd\H{o}s–Stone–Simonovits theorem \cite{Erdos1946,ES66} implies that \(\ex(n,L_k)=o(n^2)\) for every fixed \(k\).
Obtaining a polynomial improvement over quadratic space however requires a stronger quantitative bound on $\ex(n,L_k)$ for growing $k$. 

The extremal numbers for grid graphs have been studied in several recent works. 
Brada\v{c} et al. \cite{BradacJST23} established that $\ex(n,T\square P)=\Theta_{T,P}(n^{3/2})$ for any fixed tree $T$ and path $P$. Gao et al. \cite{GJLX} investigated the quantitative dependence on the grid size and showed that $\ex(n,P_k\square P_k)\leq 5k^{3/2}n^{3/2}$.
For ladder graphs, \cite{BradacJST23} explicitly established that $\ex(n,L_k) =O_k(n^{3/2})$ for fixed $k$, and a greedy application of their pruning lemma~\cite[Lemma~2.2]{BradacJST23} further yields the quantitative bound $\ex(n,L_k)=O(n^{3/2}\sqrt{k})$. 
A black-box application of these results with $k=\lfloor n^{1/4} \rfloor$ already establishes a polynomially subquadratic space bound of our ladder peeling algorithm, for example the bound from \cite{BradacJST23} yields $\ex(n,L_k)=O(n^{13/8})$ and thus an $O(n^{7/4})$ space complexity bound for our algorithm.
To obtain a sharp space bound and determine the optimal choice of $k$ in our ladder-based algorithm, we need a tight characterization of the extremal number of length-$k$ ladders in terms of both $n$ and $k$.

In \cref{sec:extreme_ladder}, we determine the extremal number of length-$k$ ladders:
\begin{theorem}\label{thm:ladder_extremal}
    $\ex(n,L_k)=\Theta(n^{3/2}+nk)$ for $2\leq k\leq \lfloor n/2\rfloor$.
\end{theorem}
Our proof adopts the auxiliary graph mechanism of \cite{BMS} and the weighted counting approach of \cite{GJLX}. Since we seek ladders whose length grows with $n$, the main challenge is to prevent the accumulation of previously used vertices from obstructing further extensions. 
Rather than counting copies of long ladders directly, we construct a weighted collection of two-step extensions by greedily selecting three-edge paths with controlled multiplicities, following the balanced supersaturation methodology in \cite{MS16}.
Next, inspired by the extension strategy for finding long rainbow paths in \cite{BFMPY}, we construct a ladder greedily while maintaining an invariant that guarantees its further extendability. The combination of these ingredients allows us to obtain a tight extremal bound without relying on expander properties or an iterative extension process.

The asymptotic order of the extremal number implies that $k=\lfloor \sqrt{n}\rfloor$ is an asymptotically optimal choice for our ladder-peeling algorithm. Combining this choice with \cref{lem:space-complexity}, we conclude that our ladder-peeling algorithm achieves a space complexity of $O(n^{3/2})$ words or equivalently $O(n^{3/2}\log n)$ bits, thus proving the first part of \cref{thm:main}.

\paragraph{Turnstile lower bound.}
Our subquadratic-space ladder-peeling algorithm crucially relies on the fact that once a ladder is found, it remains intact throughout the stream. This presents a fundamental obstacle to extending our approach to the turnstile setting. We show that this obstacle is not merely a limitation of our algorithm: any one-pass streaming algorithm for DFS in the turnstile model requires quadratic space.

Our turnstile lower bound combines two results. \cite{Savage82} showed that the internal vertices of any DFS tree form a vertex cover of size at most twice the minimum. \cite{DarkK20} showed that finding a constant-factor approximation to minimum vertex cover in a single pass over a turnstile stream requires $\Omega(n^2)$ bits. To connect the two results, we add a universal vertex to the vertex-cover instance, compute a DFS tree of the resulting connected graph, and remove the added vertex from the cover given by the tree's internal vertices. This yields a constant-factor approximation for the original graph, so the same lower bound applies to DFS tree construction.

\paragraph{Paper Organization.}
\cref{sec:algo} presents the insertion-only algorithm. \cref{sec:extreme_ladder} proves the extremal bound for ladders used in its analysis, and \cref{sec:lower} establishes the turnstile lower bound.

\paragraph{AI Disclosure.} The initial proof strategy was generated by GPT-6-Astra and GPT-6.2-Astra (OpenAI). Human contributions focus on its further development, technical refinement, simplification, exposition, and contextualization. The authors reviewed all AI-assisted content, verified every algorithm, proof, and cited result against the original sources, and take full responsibility for the content of this paper.


%% file: algo.tex
\section{Ladder-peeling Algorithm}\label{sec:algo}
In this section, we present our one-pass ladder-peeling algorithm for constructing a DFS tree. Recall that our peeling algorithm maintains all edges of the residual graph until a ladder is found, at which point it retains all edges disjoint from the ladder, stores the ladder together with at most two bridging edges per external vertex, and discards all other edges incident to the ladder.

\begin{figure}[ht]
    \centering
    \begin{tikzpicture}[
        vertex/.style={circle, fill=black, inner sep=2.5pt},
        ladderedge/.style={gray!50, thick},
        traversal/.style={->, very thick, >=stealth,shorten >=2pt, shorten <=1pt}
    ]
        \foreach \i in {1,...,7} {
            \node[vertex,label=above:{$x_{\i}$}]
                (x\i) at ({1.4*(\i-1)},1.5) {};
            \node[vertex,label=below:{$y_{\i}$}]
                (y\i) at ({1.4*(\i-1)},0) {};
        }

        \foreach \i/\j in {1/2,2/3,3/4,4/5,5/6,6/7} {
            \draw[ladderedge] (x\i) -- (x\j);
            \draw[ladderedge] (y\i) -- (y\j);
        }

        \foreach \i in {1,...,7} {
            \draw[ladderedge] (x\i) -- (y\i);
        }

        \foreach \u/\v in {x3/x2,x2/x1} {
            \draw[traversal] (\u) -- (\v);
        }

        \foreach \u/\v in {x1/y1,y1/y2,y2/y3} {
            \draw[traversal] (\u) -- (\v);
        }

        \foreach \u/\v in {
            y3/y4,y4/x4,
            x4/x5,x5/y5,
            y5/y6,y6/x6,
            x6/x7,x7/y7} {
            \draw[traversal] (\u) -- (\v);
        }

        \draw[thick] (x3.center) circle (5pt);

    \end{tikzpicture}
    \caption{The prescribed DFS traversal of $L_7$
             with entry vertex $x_3$.}
    \label{fig:ladder-traversal}
\end{figure}
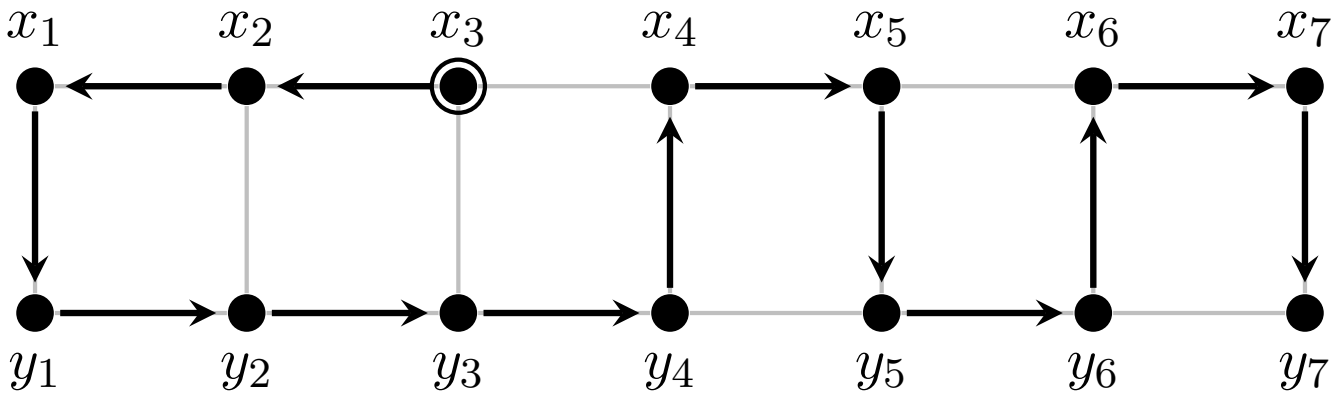

For a ladder $L_k$ with rails $x_1,\ldots,x_k,y_1,\ldots,y_k$, we designate a DFS order for each entry vertex of the ladder.
Suppose that DFS enters at $x_i$, we associate a three-stage DFS traversal order: first visit $x_i,x_{i-1},\ldots,x_2,x_1$ in decreasing index order along the same rail, then $y_1,y_2,\ldots,y_{i-1},y_i$ in increasing order along the opposite rail, and lastly zigzag through the remaining rungs $y_{i+1},x_{i+1},x_{i+2},y_{i+2},\ldots$ until the $k$-th rung. The traversal starting at $y_i$ is defined symmetrically. See \cref{fig:ladder-traversal} for an illustration.

\begin{lemma}\label{lem:ladder_corner}
Let $S\subseteq V(L_k)$ be nonempty.
At most two vertices of $S$ can appear last
across all prescribed DFS orders.
\end{lemma}

\begin{proof}
If $S$ intersects the $x$-rail, define
$x_{\min}=x_{\min\{j:x_j\in S\}}$ and
$x_{\max}=x_{\max\{j:x_j\in S\}}$.
Define $y_{\min}$ and $y_{\max}$ analogously.
We will show that regardless of the entry vertex, the last vertex of $S$ in the
corresponding DFS order belongs to
\[
    \begin{cases}
        \{x_{\min},x_{\max}\}, & \text{if $S$ intersects only the $x$-rail},\\
        \{y_{\min},y_{\max}\}, & \text{if $S$ intersects only the $y$-rail},\\
        \{x_{\max},y_{\max}\}, & \text{if $S$ intersects both rails}.
    \end{cases}
\]

By symmetry, it suffices to consider the case where DFS enters at $x_i$. The DFS order restricted to the $x$-rail is $x_i,x_{i-1},\ldots,x_1,x_{i+1},x_{i+2},\ldots,x_k$, and restricted to the $y$-rail is $y_1,y_2,\ldots,y_k$.

If $S$ intersects only the $x$-rail, its last vertex is
$x_{\min}$ or $x_{\max}$, depending on whether $S$ contains a vertex $x_j$ with $j>i$.
If $S$ intersects only the $y$-rail, its last vertex must be $y_{\max}$.
Now suppose $S$ intersects both rails.
Since every vertex on the $y$-rail is visited after $x_i,x_{i-1},\ldots,x_1$, the last vertex of $S$ cannot belong to the $x$-rail decrement segment.
The remaining vertices on each rail are visited in increasing index order, so the last vertex of $S$ must be either $x_{\max}$ or $y_{\max}$.
\end{proof}

For a vertex $v$ outside the ladder $L_k$, applying Lemma~\ref{lem:ladder_corner} to $S=N(v)\cap V(L_k)$ identifies at most two vertices that can be the last neighbor of $v$ in the prescribed DFS order, regardless of the eventual entry vertex to that ladder component.
Retaining the edges from $v$ to these vertices thus preserves the edge thus preserves the bridging edge needed to continue the DFS traversal from the ladder to $v$.

\subsection{The algorithm}
We now describe the $k$-ladder peeling algorithm for a fixed parameter \(k\). Initially, \(R=V(G)\) and $\mathcal{L}$ is an empty ordered list of extracted ladders, each of which is stored with its vertices indexed along the two rails.
We assign each bridging edge to the earliest extracted ladder containing one of its endpoints. For each ladder and each external vertex $v$, we maintain at most two such edges incident to $v$, as specified by \cref{lem:ladder_corner}.

Upon receiving an edge insertion \(uv\), the algorithm proceeds as follows:
\begin{itemize}
    \item If \(u,v\in R\), retain \(uv\) in the residual graph;
    \item If \(u,v\) belong to the same extracted ladder, ignore the insertion;
    \item Otherwise, update the bridging edges according to the above rule.
\end{itemize}

Whenever \(G[R]\) contains a copy \(\tilde L\) of \(L_k\), we append \(\tilde L\) to \(\mathcal L\), remove \(V(\tilde L)\) from \(R\), and discard all internal edges except the ladder edges. We process the edges between \(\tilde L\) and \(R\) according to the bridging-edge rule, leaving previously maintained bridging edges unchanged.

At the end of the stream, we perform DFS on the retained graph, traversing each ladder upon its first entry in the prescribed order before exploring unvisited external vertices.

\begin{theorem}\label{lem:space-complexity}
    For $2\leq k\leq \lfloor n/2\rfloor$,
    the $k$-ladder peeling algorithm returns a valid DFS tree of any connected $n$-vertex graph $G$ in the insertion-only
    model using
    \(
        O\left(\left(\frac{n^2}{k}+\ex(n,L_k)\right)\log n\right)
    \)
    bits of space.
\end{theorem}
\begin{proof}
    Let $H$ denote the graph consisting of all retained edges at the end of the stream, and let $T$ be the DFS tree
    computed on $H$.
    Note that $H$ preserves connectivity of $G$.

    To establish that $T$ is a valid DFS tree of $G$, it suffices to show that the endpoints of every discarded edge satisfy
    the ancestor-descendant relation in $T$.
    By construction, each extracted ladder forms a path in $T$ following its prescribed DFS order. Hence, this relation holds for every discarded edge internal
    to a ladder.

    Now consider a discarded bridging edge $uv$ assigned to a ladder $\tilde L$ containing $u$.
    Let $w$ be the last neighbor of $v$ in $\tilde L$ according to its prescribed DFS order.
    By \cref{lem:ladder_corner} and the bridging-edge rule, the edge $wv$ is retained in $H$.
    Since $u$ precedes $w$ in the prescribed DFS order, $u$ is an ancestor of $w$ in $T$.
    Furthermore, since $wv\in E(H)$, either $w$ is an ancestor of $v$, or $v$ is an ancestor of $w$.
    In the former case, $u$ is an ancestor of $v$. In the latter case, both $u$ and $v$ are ancestors of $w$. In either case, the ancestor-descendant relation between $u$ and $v$ has the same direction as that between $w$ and $v$. Therefore, $T$ is a valid DFS tree of $G$.

    For the space complexity, suppose that the algorithm extracts and stores $m$
    vertex-disjoint copies of $L_k$.
    The algorithm stores $O(mk)$ ladder edges and $O(mn)$ bridging edges.
    Furthermore, the residual graph is $L_k$-free after processing each insertion and thus contains at most $\ex(n,L_k)$ edges.
    Each insertion introduces at most one additional edge before the next extraction.

    Since each extraction removes $2k$ vertices from the residual graph, we have $m\leq n/(2k)$.
    Hence, the total number of stored edges is
    \[
        O\bigl(mk+mn+\ex(n,L_k)\bigr)
        = O\left(\frac{n^2}{k}+\ex(n,L_k)\right).
    \]
    The additional space required for recording the ladder
    membership and rail indices of the vertices, detecting
    ladders by exhaustive search, and computing the final
    DFS tree is $O(n)$ words.
    Consequently, the overall space complexity is
    \(
        O\left(\left({n^2}/{k}+\ex(n,L_k)\right)
        \log n\right)
    \)
    bits.
\end{proof}

%% file: Tzu_Chiao_ver_2.tex
\section{Proving the Extremal Number} \label{sec:extreme_ladder}
We will prove Theorem \ref{thm:ladder_extremal} in this section. The extremal number theorem follows as a corollary from the main theorem of this section, \ref{thm:core_ladder}.

\begin{theorem}\label{thm:core_ladder}
There is an absolute constant $c$ with the following property. Let $G$ be a simple bipartite graph with nonempty parts $A$ and $B$, where $|A|\le |B|$, and $n = \lvert A \rvert + \lvert B \rvert$. 

For all $2 \le k \le \frac n 2$, if every vertex in $B$ has degree at least $c\max(\sqrt n, k),$ then $G$ contains $L_k$.
\end{theorem}

\paragraph{From Theorem \ref{thm:core_ladder} to extremal number}

Suppose that Theorem \ref{thm:core_ladder} is true, we show that this implies $\text{ex}(n, L_k) = \Theta(n^{3/2} + nk).$

Since $L_k$ contains both $C_4$ and $P_k$, $$\text{ex}(n, L_k) \ge \max(\text{ex}(n, C_4), \text{ex}(n, P_k)) = \Omega(n^{3/2} + nk),$$ using known bounds of extremal number of $C_4$ and $P_k$ given by \cite{Erdos38,ErdosGallai59}.


On the other hand, for any given graph with $m \ge 2c(n^{3/2}+nk),$ we can find a cut that contains at least half the edges. Such subgraph must have a $r$-core with $$r =  \lceil c(\sqrt{n}+k) \rceil \ge c \max(\sqrt n, k).$$ Thus by Theorem \ref{thm:core_ladder}, the graph must contain $L_k$. This implies that $\text{ex}(n, L_k) \le O(n^{3/2}+nk).$ Combining the two bounds gives $\text{ex}(n, L_k) = \Theta(n^{3/2} + nk).$

For the remaining of the section, we will only focus on proving \ref{thm:core_ladder}. To simplify the argument, we will only keep $\lvert A \rvert$ vertices in $B$, and trim their degree to a common integer $d \ge c \max(\sqrt n, k)$. This modified graph is a subgraph of the original given graph, so finding a ladder $L_k$ in this graph suffices to prove the theorem. From now on, $G$ will refer to the modified graph.

In the following proof, we will grow ladders two rungs at a time. We aim to show that there are many candidates of this two square structure, so that we can always find an extension of two rungs. 

\begin{definition}[Local Bipartite Graph]
Fix $a \in A, b \in B$, we define the local bipartite graph $H(a, b)$ to be the induced subgraph with parts $$U = N_G(b) \setminus \{a\}, V = N_G(a) \setminus \{b\}.$$
Note that with this definition, $U \subseteq A, V \subseteq B.$
\end{definition}

Fix $a_1 \in A, b_3 \in B$, a three-edge path $b_1, a_2, b_2, a_3$ in $H(a_1, b_3)$, with $a_2, a_3 \in A, b_1, b_2 \in B$, creates a two square extension. We call such a six-vertex subgraph (together with $a_1, b_3$) a segment. Note that $a, b$ denotes the part that the vertex is in of the bipartition, not the rail it is in the ladder. The three rungs are $a_1b_1, b_2a_2, a_3b_3$, and the two rails are $(a_1, b_2, a_3)$ and $(b_1, a_2, b_3).$

\input{Figures/ladder_path}

We aim to show that we can find a large family of three edge paths, that implies a large number of possible segments to extend. We will give the results we want through the Weighted Packing Lemma \ref{lem:weighted_packing}.

\subsection{Weighted Packing Lemma}

\begin{lemma}[Weighted Packing Lemma]\label{lem:weighted_packing}
Let $H \subseteq G$ be a bipartite subgraph of $G$ with parts $U \subseteq A$ and $V \subseteq B$. For each non isolated vertex $a \in U$, we assign a weight $$w(a) = \min\left(1, \frac {d} {\deg_G(a)}\right).$$

Fix a positive integer $t$.
Let $\mathcal P$ be the set of all three edge paths
$P=(b_1,a_2,b_2,a_3)$ in $H$ with $b_1,b_2\in V$ and $a_2,a_3\in U$ for which $\deg_G(a_2) \le  \deg_G(a_3)$. There exists an assignment of path weights
$\lambda\colon\mathcal P\to\mathbb R_{\ge 0}$ with
$$
\sum_{P\in\mathcal P}\lambda(P)
\ge
\frac{t}{4}\left(
  \sum_{\substack{ab\in E(H)\\a\in U}} w(a)
  -(t+1)\left(|U|+|V|\right)
\right).
$$

The assignment $\lambda$ satisfies the following four bounds. We write $\lambda(b_1,a_2,b_2,a_3)$ for
$\lambda(P)$ when $P=(b_1,a_2,b_2,a_3)\in\mathcal P$,
and set it to zero for tuples outside $\mathcal P$.

\begin{enumerate}
\item \textbf{One edge:}
Fix an edge $ab\in E(H)$ with $a\in U$ and $b\in V$.
Sum over all paths in $\mathcal P$ that contain $ab$, in any position:
\begin{equation}\label{eq:one_edge_packing}
\sum_{\substack{P\in\mathcal P\\ ab\in E(P)}}\lambda(P)
\le tw(a).
\end{equation}

\item \textbf{Endpoints:}
Fix $b_1\in V$ and $a_3\in U$.
Sum over the two internal vertices, $a_2$ and $b_2$:
\begin{equation}\label{eq:endpoints_packing}
\sum_{a_2\in U}\sum_{b_2\in V}\lambda(b_1,a_2,b_2,a_3)
\le tw(a_3).
\end{equation}

\item \textbf{First two edges:}
Fix the first three vertices $b_1\in V$, $a_2\in U$, and $b_2\in V$.
Sum over the final vertex $a_3$:
\begin{equation}\label{eq:first_two_edges_packing}
\sum_{a_3\in U}\lambda(b_1,a_2,b_2,a_3)
\le w(a_2).
\end{equation}

\item \textbf{Last two edges:}
Fix the last three vertices $a_2\in U$, $b_2\in V$, and $a_3\in U$.
Sum over the initial vertex $b_1$:
\begin{equation} \label{eq:last_two_edges_packing}
\sum_{b_1\in V}\lambda(b_1,a_2,b_2,a_3)
\le w(a_3).
\end{equation}
\end{enumerate}
\end{lemma}
\begin{proof}
We first construct an assignment satisfying the four upper
bounds. We then show that, if its total weight were too small,
we could find another path whose weight could still be increased.

Start with $\lambda(P)=0$ for every $P\in\mathcal P$. Call an inequality of a bound \emph{tight} if the equality holds.
Whenever a path has no tight bound among these six, increase its weight by the smallest difference between a right-hand side and its current left-hand side among the six.
This preserves all four upper bounds and makes at least one new inequality tight. Since weights only increase and there are finitely many instances, the procedure terminates. Write $W=\sum_{P\in\mathcal P}\lambda(P)$
for the final total weight. Since this never violates any of the four upperbound, it only remains to prove the lower bound on $W$.

We define the weight of an edge $ab$ with $a\in U$ is $w(a)$. We will delete some of the edges according to some given rules, upperbound the total weight of the edges we deleted, and show that there is no edges left. By doing so, we can provide a lowerbound of the total weight of the paths.

First, we delete all edges whose bound \eqref{eq:one_edge_packing}
is tight. Their total edge weight is at most $3W/t$, because
$$t
\sum_{\substack{ab\in E(H),\,a\in U\\\eqref{eq:one_edge_packing}\text{ is tight}}} w(a)
=
\sum_{\substack{ab\in E(H),\,a\in U\\\eqref{eq:one_edge_packing}\text{ is tight}}}
\ \sum_{\substack{P\in\mathcal P\\ab\in E(P)}}\lambda(P)
\le 3W.
$$
The equality is by bound \eqref{eq:one_edge_packing} is tight, the inequality is by that we counting each path at most three times, once for each of its three edges.

For each $b\in V$, let $J(b)$ be the sum of $w(a)$ over
vertices $a\in U$ for which the endpoint bound \eqref{eq:endpoints_packing} for $b,a$ is tight.
Then
\[
t\sum_{b\in V}J(b)\le W,
\]
because the sum of the tight bounds counts each path at most once, for its own pair of endpoints.

Now repeatedly delete all edges adjacent to a vertex of $U$ with no more than $t+1$ remaining neighbors, or a vertex $b\in V$ whose remaining incident edges have total weight no more than $t+1+J(b)$. A deletion to a vertex in $U$ removes edge weight at most $t+1$, since each edge has weight at most one. A deletion to a vertex in $b \in V$ costs at most $t + 1 + J(b)$. Each vertex is deleted at most once, so this second round of deletions removes edge weight at most
$$
(t+1)(|U|+|V|)+\sum_{b\in V}J(b)
\le (t+1)(|U|+|V|)+\frac Wt.
$$

Finally, we show that no edges remain after the deletions. 

Suppose an edge remains. Choose a vertex $b_2\in V$ incident to a remaining edge with maximum remaining total incident edge weight. Among its remaining
neighbors, choose a vertex $a_2$ of minimum degree in $G$. We will extend the edge $a_2b_2$ to a path whose six bounds all have room for an increase.

First, choose a remaining neighbor $b_1 \neq b_2$ of $a_2$ such that the first two edges bound \eqref{eq:first_two_edges_packing} for $b_1,a_2,b_2$ is not tight. Such $b_1$ must exist, since for fixed $b_1, a_2, b_2$, if \eqref{eq:first_two_edges_packing} is tight, then
$$\sum_{a_3 \in U} \lambda(b_1, a_2, b_2, a_3) = w(a_2).$$
We enumerate all possible $b_1$ that bound \eqref{eq:first_two_edges_packing} is tight, for all such $b_1$ the summation is $w(a_2)$, so by bound \eqref{eq:one_edge_packing} there is at most $t$ such $b_1$. Since $a_2$ has $t + 2$ remaining neighbors, after excluding $b_2$ and the at most $t$ candidate that makes bound \eqref{eq:first_two_edges_packing} tight, there are still at least one neighbor we can choose as $b_1$.

Next choose $a_3$ among the remaining neighbors of $b_2$.
There are three possible cases that we will exclude a candidate:
\begin{enumerate}
\item $a_3=a_2.$ This excludes edge weight at most $1$.
\item The last-two-edges bound \eqref{eq:last_two_edges_packing} for $a_2,b_2,a_3$ is tight. \eqref{eq:one_edge_packing} bounds the sum of the excluded weight by $tw(a_2)\le t$.
\item The endpoint bound \eqref{eq:endpoints_packing} for $b_1,a_3$ is tight. The sum of the excluded weight is at most $J(b_1)$ by definition.
\end{enumerate}
The excluded edges at $b_2$ therefore have total weight at most
$t+1+J(b_1)$, which is less than the remaining incident edge weight at $b_1$.
The weight at $b_2$ is at least the weight at $b_1$ since we choose $b_2$ to maximize total remaining incident edge weight. Thus a candidate $a_3$ remains.

The path $b_1,a_2,b_2,a_3$ is simple. It belongs to $\mathcal P$ because $a_2$ has minimum $G$-degree among the remaining neighbors of $b_2$, so $\deg_G(a_2)\le\deg_G(a_3)$. None of its bounds is tight by our choice. We could therefore increase its weight, contradicting the termination. We can conclude that no edge remains after the deletion.

Since no edge remains, the bounds from deletion account for the
entire original edge weight:
$$
\sum_{\substack{(a,b)\in E(H)\\a\in U}}w(a)
\le
\frac{3W}{t}+(t+1)(|U|+|V|)+\frac Wt.
$$
Rearranging gives the claimed lower bound on $W$.
\end{proof}

\subsection{Total Segment Weight Lemma}

We now apply the Weighted Packing Lemma \ref{lem:weighted_packing} to all local bipartite subgraph $H(a_1, b_3)$ to provide a lowerbound of the total segment weight. We define the weight of a segment $a_1, b_1, a_2, b_2, a_3, b_3$ with the weight of the path $\lambda(b_1, a_2, b_2, a_3)$. Since the weight can be different in different local bipartite subgraphs, we use $\lambda_{a, b}$ to denote the weight we obtain for subgraph $H(a, b)$, and $\mathcal{P}(a,b)$ be the family of length allowed path in subgraph $H(a,b)$ defined in the previous subsection.

\begin{lemma}[Total Segment Weight Lemma] \label{lem:total_segment_weight}
There exists absolute constant $\gamma, C > 0$ such that if $d \ge 4$ and $d^2 \ge C(t+1)n$, then
$$
\sum_{a_1 \in A} \sum_{b_3 \in B} \sum_{P \in \mathcal{P}(a_1, b_3)} \lambda_{(a_1, b_3)}(P) \ge \gamma m t d^2.
$$
\end{lemma}

\begin{proof}
For each $a_1 \in A, b_3 \in B$, apply Lemma~\ref{lem:weighted_packing} to $H(a_1,b_3)$. Summing the resulting lower bounds gives
$$
\begin{aligned}
&\sum_{a_1\in A}\sum_{b_3\in B}
  \sum_{P\in\mathcal P(a_1,b_3)}\lambda_{a_1,b_3}(P)\\
&\qquad\ge \frac{t}{4}\Biggl[
  \sum_{a_1\in A}\sum_{b_3\in B}
  \sum_{\substack{a_2b_2\in E(H(a_1,b_3))\\ a_2\in A,\ b_2\in B}}
  w(a_2)
  -(t+1)\sum_{a_1\in A}\sum_{b_3\in B}
  |V(H(a_1,b_3))|
  \Biggr].
\end{aligned}
$$
We bound the two sums on the right hand side separately, calling the first the Edge term and the second the Vertex term.

\paragraph{Edge term.}
Fix an edge $a_2b_2\in E(G)$ with $a_2\in A$ and $b_2\in B$. For $a_1, b_3$, $a_2b_2$ is in $H(a_1,b_3)$ when $a_1\in N_G(b_2)\setminus\{a_2\}$ and $b_3\in N_G(a_2)\setminus\{b_2\}.$ There are $d-1$ choices for such $a_1$ and $\deg_G(a_2)-1$ such choices for $b_3$, which is $(d-1)(\deg_G(a_2) - 1)$ local bipartite graphs that contain edge $a_2b_2$.

In each of these local graphs, the edge contributes weight $w(a_2)$ to the edge sum in Lemma~\ref{lem:weighted_packing}.
Counting the contribution of each edge of $G$ gives
$$
\sum_{a_1\in A}\sum_{b_3\in B}
\sum_{\substack{a_2b_2\in E(H(a_1,b_3))\\a_2\in A,\ b_2\in B}}
w(a_2)
=
\sum_{\substack{a_2b_2\in E(G)\\a_2\in A,\ b_2\in B}}
(d-1)(\deg_G(a_2)-1)w(a_2).
$$

The vertices $a_2\in A$ with $\deg_G(a_2)<d/2$ are incident to at most $\lvert B \rvert d/2=m/2$ edges. Thus at least $m/2$ edges have $\deg_G(a_2)\ge d/2$. Since $d-1\ge d/2$ and $\deg_G(a_2)-1\ge\deg_G(a_2)/2$ by $d \ge 4$. For each such edge
$$
(d-1)(\deg_G(a_2)-1)w(a_2) \ge \frac{d}{4}\deg_G(a_2)w(a_2).
$$
By the definition of $w(a_2)$, we have 
$$\deg_G(a_2)w(a_2)=\min\{d,\deg_G(a_2)\}\ge d/2
.$$
Each of these edges therefore contributes at least $d^2/8$ to the summation, so the sum of the edge term is at least $md^2/16$.

\paragraph{Vertex term.}
Since for fixed $a_1, b_3,$ we know that
$$
\lvert V(H(a_1, b_3)) \rvert \le \deg_G(a_1) + \deg_G(b_3).
$$
Therefore,
$$
\sum_{a_1\in A}\sum_{b_3\in B}\lvert V(H(a_1,b_3)) \rvert \le \lvert A \rvert \sum_{b_3 \in B} \deg_G(b_3) +  \lvert B \rvert \sum_{a_1 \in A} \deg_G(a_1)
\le nm.
$$

\paragraph{Combine the bounds.}
Substituting these estimates into the sum of the packing
inequalities gives
$$
\sum_{a_1\in A}\sum_{b_3\in B}
\sum_{P\in\mathcal P(a_1,b_3)}\lambda_{a_1,b_3}(P)
\ge
\frac{t}{4}\left(\frac{md^2}{16}-(t+1)nm\right).
$$
Choosing $C=32$ and $\gamma=1/128$, then $d^2\ge32(t+1)n$,  $(t+1)nm\le md^2/32$. The right hand side is therefore at least $mtd^2/128$, proving the lemma.
\end{proof}

\subsection{The Auxiliary Multigraph}

The auxiliary multigraph records which segments can
attach to each rung and where they lead.\cite[Lemma~5.14]{GJLX} use codegree-based weights on
three-rung ladders. We instead assign weights to our segments using
the path packing from \cref{lem:weighted_packing}.
Recall that the path $P=(b_1,a_2,b_2,a_3)$ in $H(a_1,b_3)$
gives the segment with rungs
$$
(e_-,e_0,e_+)=((a_1,b_1),(b_2,a_2),(a_3,b_3)).
$$
We use only segments whose defining paths have positive
weight. For such a segment $\sigma$, set
$$
\omega(\sigma)=\frac{\lambda_{a_1,b_3}(P)}{td^2}.
$$
Dividing by $td^2$ makes the total weight at least $\gamma m$,
by the Total Segment Weight Lemma \ref{lem:total_segment_weight}.

The auxiliary multigraph $\widehat{\Gamma}$ has vertex set $E(G)\times\{-,+\}$. The copies $(e,-)$ and $(e,+)$ record whether $e$ is the first or the last rung of a segment.
For each segment $\sigma=(e_-,e_0,e_+)$, put one edge of weight $\omega(\sigma)$ between $(e_-,-)$ and $(e_+,+)$. 
Segments with the same end rungs but different middle rungs give parallel edges. We keep them separate, since one middle rung may meet the current ladder while another
does not.

\input{Figures/auxiliary_graph}

Let $\mathcal{T}$ be the family of segments represented in $\widehat{\Gamma}$. For an auxiliary vertex $s=(e,\varepsilon)$, where $\varepsilon\in\{-,+\}$, call $\varepsilon$ the \emph{type} of $s$ and write $e(s)=e$ for its edge in $G$. A vertex of type $-$ represents the first rung of each segment incident to it, and a vertex of type $+$ represents the last rung.
Let $\mathcal{T}(s)$ be the set of segments whose auxiliary edges are incident to $s$.

For $\sigma=(e_-,e_0,e_+)\in\mathcal{T}(s)$, let $s_\sigma$
be the other endpoint of $s$ in this auxiliary edge. To use  $\sigma$ from $s$, we take its rungs in the order
$$
(e(s),e_0,e(s_\sigma)).
$$
The same segment can be used from either end.

For a subfamily $\mathcal{T}'\subseteq\mathcal{T}$, write
$$\omega(\mathcal{T}')=\sum_{\sigma\in\mathcal{T}'}\omega(\sigma).
$$

For an auxiliary vertex $s$ and a set $S\subseteq V(\widehat{\Gamma})$, the total weight from $s$ to $S$ is
$$
\omega(s,S)= \sum_{\substack{\sigma\in\mathcal{T}(s)\\s_\sigma\in S}} \omega(\sigma).
$$
For a single destination $s'$, write
$\omega(s,s')=\omega(s,\{s'\})$.
The weighted degree of $s$ is
$$
\operatorname{wdeg}(s)=\omega(\mathcal{T}(s)).
$$

When we work in a subgraph of $\widehat{\Gamma}$, the family
$\mathcal{T}$ consists only of the segments whose auxiliary
edges remain, and their weights are unchanged.

\subsection{Bounds on Segment Weights}
\label{sec:bounds}

We now bound how much weight can use a prescribed vertex or lead to a prescribed end rung.

For a segment
$\sigma=(a_1b_1,b_2a_2,a_3b_3)\in\mathcal{T}(s)$,
consider the four vertices outside the rung $e(s)$.
The \emph{exceptional vertex} is $b_2$ if $s$ has type $-$
and $a_2$ if $s$ has type $+$. The other three are
\emph{ordinary vertices}. We distinguish these positions
because the bounds for a prescribed vertex have different
sizes.

\begin{lemma}[Segment weight bounds]\label{lem:weights}
The following statements hold.
\begin{enumerate}

\item If $s=(a_1b_1,-)$ and $s'=(a_3b_3,+)$, then
\[
\omega(s,s')\le \frac{w(a_3)}{d^2}.
\]

\item Fix an edge $f\in E(G)$. For each segment $\sigma$, let
$e_0(\sigma)$ denote its middle rung $b_2a_2$.
Summing over all segments with middle rung edge $f$, we have
$$
\sum_{\substack{\sigma\in\mathcal{T}\\e_0(\sigma)=f}}
\omega(\sigma)\le 1.
$$

\item Fix an auxiliary vertex $s$ and a set $F\subseteq V(G)$.
For each $\sigma\in\mathcal{T}(s)$, let
$\operatorname{Ord}_s(\sigma)$ be its three ordinary vertices,
and let $\operatorname{Exc}_s(\sigma)$ be its exceptional vertex,
both taken relative to $s$. Then
$$
\sum_{\substack{\sigma\in\mathcal{T}(s)\\
                \operatorname{Ord}_s(\sigma)\cap F\ne\emptyset}}
\omega(\sigma)
\le \frac{3}{d}\max\{|F\cap A|,|F\cap B|\}.
$$
Also, for every fixed vertex $v\in V(G)$,
\[
\sum_{\substack{\sigma\in\mathcal{T}(s)\\
                \operatorname{Exc}_s(\sigma)=v}}
\omega(\sigma)\le \frac1t.
\]
\end{enumerate}
Moreover, $\operatorname{wdeg}(s)\le 1$ for every auxiliary
vertex $s$.
\end{lemma}

\begin{proof}

Recall that $w(a)\le 1$ and $\deg_G(a)w(a)\le d$ for every
$a\in A$ incident to an edge, and every vertex of $B$ has degree
$d$. To turn a path-weight bound into a segment-weight
bound, we divide by $td^2$.

\paragraph{1. Weight between fixed end rungs.}
Fix $s=(a_1b_1,-)$ and $s'=(a_3b_3,+)$.
The indices $a_1,b_3$ determine the local graph, and all
defining paths have endpoints $b_1,a_3$. Thus
\[
\omega(s,s')
=\frac{1}{td^2}
  \sum_{a_2\in A}\sum_{b_2\in B}
  \lambda_{a_1,b_3}(b_1,a_2,b_2,a_3).
\]
Tuples outside the allowed path family contribute zero.
By \eqref{eq:endpoints_packing}, the double sum is at most
$tw(a_3)$. This gives $\omega(s,s')\le w(a_3)/d^2$.

\paragraph{2. Weight through a fixed middle rung.}
Fix $f=b_2a_2\in E(G)$, with $a_2\in A$ and $b_2\in B$.
If a segment has middle rung $f$, its defining path uses
$f$ in a local graph $H(a_1,b_3)$ with
$a_1\in N_G(b_2)$ and $b_3\in N_G(a_2)$. There are at most
$d\deg_G(a_2)$ such pairs. For each pair,
\eqref{eq:one_edge_packing} bounds the total segment weight
through $f$ by $w(a_2)/d^2$. Adding over the pairs gives
\[
\sum_{\substack{\sigma\in\mathcal{T}\\e_0(\sigma)=f}}
\omega(\sigma)
\le d\deg_G(a_2)\frac{w(a_2)}{d^2}.
\]
The right-hand side is at most $1$ because
$\deg_G(a_2)w(a_2)\le d$.

\paragraph{3. Weight using forbidden vertices.}
Fix $s$ and $F\subseteq V(G)$. We first bound the weight
of segments intersecting $F$ at an ordinary vertex, then bound
the weight of segments with exceptional vertex $v$ for a
fixed $v\in V(G)$.

\noindent\textbf{Case 1: $s=(a_1b_1,-)$.}
The ordinary vertices are $a_2,a_3,b_3$.
\begin{enumerate}
\item Fix $a_2$. For each $b_3\in N_G(a_2)$, the local
graph is fixed and the path uses $b_1a_2$.
By \eqref{eq:one_edge_packing}, the weight summed over
these choices is at most
\[
\sum_{b_3\in N_G(a_2)}\frac{w(a_2)}{d^2}
\le \frac1d.
\]
\item Fix $a_3$. For each $b_3\in N_G(a_3)$, the local
graph and the path endpoints $b_1,a_3$ are fixed.
By \eqref{eq:endpoints_packing}, the weight is at most
\[
\sum_{b_3\in N_G(a_3)}\frac{w(a_3)}{d^2}
\le \frac1d.
\]
\item Fix $b_3$. The local graph is fixed. Group the paths
by their first edge $b_1a_2$. By \eqref{eq:one_edge_packing},
the weight is at most
\[
\sum_{a_2\in N_G(b_1)}\frac{w(a_2)}{d^2}
\le \frac1d,
\]
since $b_1$ has $d$ neighbors.
\end{enumerate}
Each segment meeting $F$ at an ordinary vertex is counted
at least once when we sum these bounds over
$a_2,a_3\in F\cap A$ and $b_3\in F\cap B$. Therefore
\[
\sum_{\substack{\sigma\in\mathcal{T}(s)\\
          \operatorname{Ord}_s(\sigma)\cap F\ne\emptyset}}
\omega(\sigma)
\le \frac{2|F\cap A|+|F\cap B|}{d}.
\]

The exceptional vertex is $b_2$. Fix $b_2=v$; if $v\notin B$,
there are no such segments. Otherwise, sum over
$a_2\in N_G(b_1)$ and $b_3\in N_G(a_2)$. These choices fix
the local graph and the first two edges of the defining
path, so \eqref{eq:first_two_edges_packing} gives
\[
\sum_{\substack{\sigma\in\mathcal{T}(s)\\
                \operatorname{Exc}_s(\sigma)=v}}
\omega(\sigma)
\le \frac1{td^2}
   \sum_{a_2\in N_G(b_1)}
   \sum_{b_3\in N_G(a_2)}w(a_2).
\]
The inner sum is $\deg_G(a_2)w(a_2)\le d$, and there are
$d$ choices of $a_2$. Thus the bound is at most $1/t$.

\smallskip
\noindent\textbf{Case 2: $s=(a_3b_3,+)$.}
The ordinary vertices are $b_2,a_1,b_1$.
\begin{enumerate}
\item Fix $b_2$. For each $a_1\in N_G(b_2)$, the local graph
is fixed and the path uses $b_2a_3$. By
\eqref{eq:one_edge_packing}, the weight is at most
\[
\sum_{a_1\in N_G(b_2)}\frac{w(a_3)}{d^2}
=\frac{w(a_3)}d\le\frac1d.
\]
\item Fix $a_1$. The local graph is fixed. Group the paths
by their last edge $b_2a_3$. By \eqref{eq:one_edge_packing},
the weight is at most
\[
\sum_{b_2\in N_G(a_3)}\frac{w(a_3)}{d^2}
\le \frac1d.
\]
\item Fix $b_1$. For each $a_1\in N_G(b_1)$, the local graph
and the path endpoints $b_1,a_3$ are fixed.
By \eqref{eq:endpoints_packing}, the weight is at most
\[
\sum_{a_1\in N_G(b_1)}\frac{w(a_3)}{d^2}
=\frac{w(a_3)}d\le\frac1d.
\]
\end{enumerate}
Summing over $b_2,b_1\in F\cap B$ and $a_1\in F\cap A$
gives
\[
\sum_{\substack{\sigma\in\mathcal{T}(s)\\
          \operatorname{Ord}_s(\sigma)\cap F\ne\emptyset}}
\omega(\sigma)
\le \frac{|F\cap A|+2|F\cap B|}{d}.
\]
Thus in either case the ordinary weight is at most
$3\max\{|F\cap A|,|F\cap B|\}/d$.

The exceptional vertex is $a_2$. Fix $a_2=v$; if $v\notin A$,
there are no such segments. Otherwise, sum over
$b_2\in N_G(a_3)$ and $a_1\in N_G(b_2)$. These choices fix
the local graph and the last two edges of the defining
path. By \eqref{eq:last_two_edges_packing},
\[
\sum_{\substack{\sigma\in\mathcal{T}(s)\\
                \operatorname{Exc}_s(\sigma)=v}}
\omega(\sigma)
\le \frac1{td^2}
   \sum_{b_2\in N_G(a_3)}
   \sum_{a_1\in N_G(b_2)}w(a_3).
\]
The inner sum is $dw(a_3)$. Therefore the right-hand side
is $\deg_G(a_3)w(a_3)/(td)\le 1/t$.

\paragraph{Maximum weighted degree.}
For $s=(a_1b_1,-)$, group the incident segments by $a_2$.
There are at most $d$ choices in $N_G(b_1)$, each with
weight at most $1/d$ by Case~1. Thus
$\operatorname{wdeg}(s)\le 1$.
For $s=(a_3b_3,+)$, group the incident segments by $b_2$.
There are at most $\deg_G(a_3)$ choices in $N_G(a_3)$, each
with weight at most $w(a_3)/d$ by Case~2. Hence
$\operatorname{wdeg}(s)\le \deg_G(a_3)w(a_3)/d\le 1$.    
\end{proof}

\subsection{Growing the Ladder}
\label{sec:verify}

We first find a subgraph of $\widehat{\Gamma}$ in which
every vertex has enough incident weight to extend a ladder.
We then show how to choose an extension that avoids the
vertices already used and leaves enough choices at the
new end rung.

\paragraph{Pruning the auxiliary multigraph.}
Let $\rho=\gamma/4$ and choose a fixed integer $t\ge 8/\rho$.
Take the constant in the lower bound on $d$ large enough that
\[
d\ge 4,\qquad d^2\ge C(t+1)n,\qquad
\frac{3k}{d}\le\frac{\rho}{8},\qquad
\frac{4k}{\rho d}\le\frac{\rho}{8},
\]
where $C$ is the constant in
Lemma~\ref{lem:total_segment_weight}. This is possible because
$d$ is at least a sufficiently large constant times
$\max\{\sqrt n,k\}$.

By Lemma~\ref{lem:total_segment_weight}, the normalized
segment weights sum to at least $\gamma m$.
Repeatedly delete any auxiliary vertex of current weighted
degree less than $\rho$, together with its incident edges.
There are at most $2m$ deletions, and each removes weight
less than $\rho$. Thus the remaining weight is at least
\[
\gamma m-2m\rho=\frac{\gamma m}{2}>0.
\]
In the remaining subgraph every vertex has weighted degree
at least $\rho$. From now on, all segment families and weight
sums refer to this subgraph. The upper bounds of
Lemma~\ref{lem:weights} still hold, since we have only removed
segments.

\paragraph{Weight using previously used vertices.}
For an auxiliary vertex $s$ and a set $F\subseteq V(G)$,
define
\[
\begin{aligned}
\omega_{\rm ord}(s,F)
&=\sum_{\substack{\sigma\in\mathcal{T}(s)\\
                  \operatorname{Ord}_s(\sigma)\cap F\ne\emptyset}}
  \omega(\sigma),\\
\omega_{\rm exc}(s,F)
&=\sum_{\substack{\sigma\in\mathcal{T}(s)\\
                  \operatorname{Exc}_s(\sigma)\in F}}
  \omega(\sigma).
\end{aligned}
\]
Suppose that $|F\cap A|,|F\cap B|<k$. By
Lemma~\ref{lem:weights},
\[
\omega_{\rm ord}(s,F)\le\frac{3k}{d}\le\frac{\rho}{8}.
\]
For each fixed $v\in V(G)$, the same lemma gives
$\omega_{\rm exc}(s,\{v\})\le 1/t\le\rho/8$.
The ordinary bound already controls the entire set $F$.
For exceptional vertices, we instead make sure that the
new end rung has low exceptional weight.

\paragraph{Weight leading to blocked vertices.}
Call an auxiliary vertex $s'$ \emph{blocked by $F$} if
$\omega_{\rm exc}(s',F)>\rho/4$, and let
$\operatorname{Block}(F)$ be the set of such vertices.
We bound $\omega(s,\operatorname{Block}(F))$ separately
for the two types of $s$.

\begin{enumerate}
\item \textbf{Case 1: $s$ has type $+$.}
Only vertices of type $-$ can be destinations from $s$.
When we sum $\omega_{\rm exc}(s',F)$ over all vertices $s'$
of type $-$, each segment with exceptional vertex $b_2\in F$
is counted once, at its type-$-$ endpoint.
Group those segments by their middle rung:
\[
\sum_{\substack{s'\\s'\text{ has type }-}}
\omega_{\rm exc}(s',F)
=
\sum_{b_2\in F\cap B}
\sum_{\substack{f\in E(G)\\b_2\in f}}
\sum_{\substack{\sigma\in\mathcal T\\e_0(\sigma)=f}}
\omega(\sigma).
\]
Here $b_2\in f$ means that $b_2$ is an endpoint of $f$.
Each middle edge carries total segment weight at most $1$,
and each $b_2$ is incident to $d$ edges. Thus the sum is
at most $d|F\cap B|$.
Since each blocked vertex contributes more than $\rho/4$,
at most $4d|F\cap B|/\rho$ vertices of type $-$ are blocked.
The fixed-end-rung bound gives $\omega(s,s')\le 1/d^2$
for each of them. Consequently,
\[
\omega(s,\operatorname{Block}(F))
\le \frac{4|F\cap B|}{\rho d}.
\]

\item \textbf{Case 2: $s$ has type $-$.}
Only vertices of type $+$ can be destinations from $s$.
For a destination $s'=(a_3b_3,+)$, the fixed-end-rung
bound gives $\omega(s,s')\le w(a_3)/d^2$. We therefore
bound the sum of $w(a_3)$ over blocked destinations,
rather than counting them.

In the sum below, $(a_3b_3,+)$ ranges over the surviving
type-$+$ vertices, and $a_2$ is the $A$-endpoint of the
middle rung of $\sigma$. Expanding the exceptional
weight at each destination gives
\[
\sum_{s'=(a_3b_3,+)}w(a_3)\omega_{\rm exc}(s',F)
=
\sum_{\substack{\sigma\in\mathcal T\\a_2\in F\cap A}}
w(a_3)\omega(\sigma),
\]
where $a_3$ on the right is the $A$-endpoint of the last
rung of $\sigma$.
The degree order $\deg_G(a_2)\le\deg_G(a_3)$ in the packing
lemma implies $w(a_3)\le w(a_2)$. For a fixed $a_2$, there
are $\deg_G(a_2)$ possible middle edges containing it, and
each carries at most $1$ total segment weight. The
contribution of that $a_2$ is therefore at most
$\deg_G(a_2)w(a_2)\le d$. Summing over $a_2\in F\cap A$
bounds the displayed sum by $d|F\cap A|$.
It follows that
\[
\frac{\rho}{4}
\sum_{\substack{s'=(a_3b_3,+)\\s'\in\operatorname{Block}(F)}}
w(a_3)
\le d|F\cap A|.
\]
Using $\omega(s,s')\le w(a_3)/d^2$ and summing over the
blocked destinations gives
\[
\omega(s,\operatorname{Block}(F))
\le \frac{4|F\cap A|}{\rho d}.
\]
\end{enumerate}
In either case,
$\omega(s,\operatorname{Block}(F))\le 4k/(\rho d)\le\rho/8$.

\subsection{Extending the Ladder}

\begin{lemma}[Extending a ladder]\label{lem:extend}
Let $k\ge2$ and $\rho>0$. Let $\widehat{\Gamma}'$ be a
nonempty subgraph of the auxiliary multigraph
$\widehat{\Gamma}$. Compute all segment families, weights,
and blocked sets in $\widehat{\Gamma}'$, with
\[
\operatorname{Block}(F)=
\{s'\in V(\widehat{\Gamma}'):\omega_{\rm exc}(s',F)>\rho/4\}.
\]
Suppose that:
\begin{enumerate}[label=\textnormal{(\roman*)}]
\item Every $s\in V(\widehat{\Gamma}')$ has
$\operatorname{wdeg}(s)\ge\rho$.
\item For every $F\subseteq V(G)$ with $|F\cap A|,|F\cap B|<k$
and every $s\in V(\widehat{\Gamma}')$,
\[
\omega_{\rm ord}(s,F)\le\frac{\rho}{8}
\qquad\text{and}\qquad
\omega(s,\operatorname{Block}(F))\le\frac{\rho}{8}.
\]
\item For every $s\in V(\widehat{\Gamma}')$ and $v\in V(G)$,
\[
\omega_{\rm exc}(s,\{v\})\le\frac{\rho}{8}.
\]
\end{enumerate}
Then $G$ contains a copy of $L_k$.
\end{lemma}

\begin{proof}
We grow a ladder two rungs at a time. Let
$e_1,\ldots,e_\ell$ be its rungs in order, let $F$
be its vertex set, and choose an auxiliary vertex $s$
with $e(s)=e_\ell$. We maintain the invariant
\begin{equation}\label{eq:invariant}
\omega_{\rm exc}(s,F)\le\frac{\rho}{2}.
\end{equation}

\paragraph{Start with one rung.}
Choose any $s\in V(\widehat{\Gamma}')$ and take $e(s)$
as the only rung. No segment in $\mathcal{T}(s)$ has
its exceptional vertex in $e(s)$, so
$\omega_{\rm exc}(s,F)=0$.

\paragraph{Choose the next two rungs.}
Suppose $\ell<k$. Each rung has one vertex in each
part, and the rungs are disjoint, so
$|F\cap A|=|F\cap B|=\ell<k$.
Exclude a segment $\sigma\in\mathcal{T}(s)$ if any of the
following holds:
\begin{enumerate}
\item $\operatorname{Ord}_s(\sigma)\cap F\ne\emptyset$;
\item $\operatorname{Exc}_s(\sigma)\in F$;
\item $s_\sigma\in\operatorname{Block}(F)$.
\end{enumerate}
By condition (ii) and \eqref{eq:invariant}, the total
excluded weight is at most
\[
\omega_{\rm ord}(s,F)+\omega_{\rm exc}(s,F)
+\omega(s,\operatorname{Block}(F))
\le\frac{\rho}{8}+\frac{\rho}{2}+\frac{\rho}{8}
=\frac{3\rho}{4}.
\]
Condition (i) gives $\operatorname{wdeg}(s)\ge\rho$, so
some segment $\sigma$ remains. Set $s'=s_\sigma$ and append
the rungs $e_0(\sigma)$ and $e(s')$, in that order.
The four vertices of these rungs are outside $F$ by
the first two exclusions. The segment supplies the two
edges joining the rails across each new rung boundary,
so the enlarged ladder has $\ell+2$ rungs.

\paragraph{Check the invariant at the new end.}
Let $F'$ be the vertex set of the enlarged ladder.
Since $s'\notin\operatorname{Block}(F)$, we have
$\omega_{\rm exc}(s',F)\le\rho/4$.
All exceptional vertices at $s'$ lie in one part:
$B$ if $s'$ has type $-$, and $A$ if it has type $+$.
Only the two vertices of $F'\setminus F$ in that part
can contribute new exceptional weight. By condition (iii),
\[
\omega_{\rm exc}(s',F'\setminus F)\le 2\cdot\frac{\rho}{8}.
\]
Since $F$ and $F'\setminus F$ are disjoint, we obtain
\[
\omega_{\rm exc}(s',F')
=\omega_{\rm exc}(s',F)+\omega_{\rm exc}(s',F'\setminus F)
\le\frac{\rho}{4}+\frac{\rho}{4}
=\frac{\rho}{2}.
\]
Thus \eqref{eq:invariant} holds at the new end.

Repeat until there are at least $k$ rungs. Taking the
first $k$ rungs gives a copy of $L_k$.
\end{proof}

The pruned multigraph has minimum weighted degree at least \(\rho\). The bounds on ordinary vertices and blocked destinations, together with \(1/t\le\rho/8\) for each exceptional vertex, verify the remaining hypotheses of Lemma \ref{lem:extend}. Thus, Lemma \ref{lem:extend} therefore proves Theorem \ref{thm:ladder_extremal}.

%% file: Figures/ladder_path.tex
\begin{figure}[htbp]
  \centering
  \begin{tikzpicture}[
    x=1.8cm, y=0.85cm,
    vertex/.style={circle, fill=black, inner sep=0pt, minimum size=5pt},
    base edge/.style={draw=gray!70, line width=0.8pt},
    path edge/.style={draw=blue!75!black, line width=1.5pt}
  ]
    \node[vertex, label=above:{$a_1$}] (a1) at (0,1) {};
    \node[vertex, label=above:{$b_2$}] (b2) at (1,1) {};
    \node[vertex, label=above:{$a_3$}] (a3) at (2,1) {};
    \node[vertex, label=below:{$b_1$}] (b1) at (0,0) {};
    \node[vertex, label=below:{$a_2$}] (a2) at (1,0) {};
    \node[vertex, label=below:{$b_3$}] (b3) at (2,0) {};

    \draw[base edge] (b2) -- (a1) -- (b1);
    \draw[base edge] (a2) -- (b3) -- (a3);
    \draw[path edge] (b1) -- (a2) -- (b2) -- (a3);
  \end{tikzpicture}
  \caption{An example of a segment. The blue three-edge path completes the two squares.
    The four gray edges come from the two neighbor sets.}
  \label{fig:ladder-segment}
\end{figure}
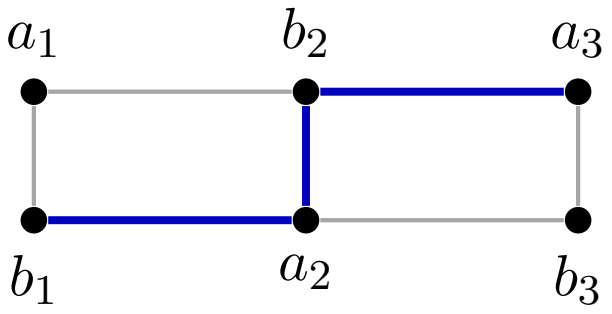

%% file: Figures/auxiliary_graph.tex
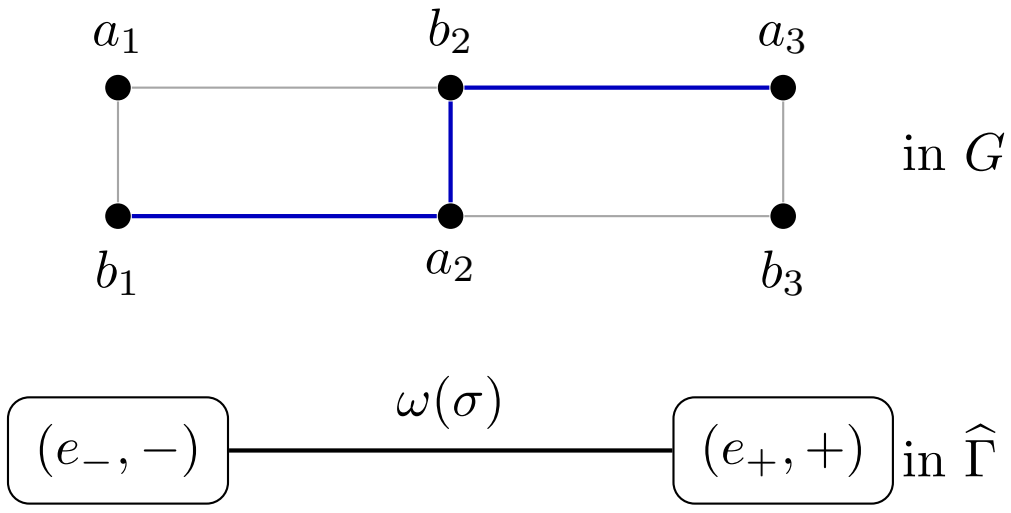
\begin{figure}[htbp]
  \centering
  \begin{tikzpicture}[font=\small,
    point/.style={circle,fill=black,inner sep=1.7pt},
    aux vertex/.style={draw,rounded corners,inner sep=5pt}]
    \node[point,label=above:{$a_1$}] (a1) at (0,2.4) {};
    \node[point,label=above:{$b_2$}] (b2) at (2.2,2.4) {};
    \node[point,label=above:{$a_3$}] (a3) at (4.4,2.4) {};
    \node[point,label=below:{$b_1$}] (b1) at (0,1.55) {};
    \node[point,label=below:{$a_2$}] (a2) at (2.2,1.55) {};
    \node[point,label=below:{$b_3$}] (b3) at (4.4,1.55) {};
    \draw[gray!70] (b2)--(a1)--(b1) (a2)--(b3)--(a3);
    \draw[blue!75!black,thick] (b1)--(a2)--(b2)--(a3);
    \node[anchor=west] at (5.05,1.975) {in $G$};
    \node[aux vertex] (first) at (0,0) {$(e_-,-)$};
    \node[aux vertex] (last) at (4.4,0) {$(e_+,+)$};
    \draw[thick] (first)--node[above] {$\omega(\sigma)$} (last);
    \node[anchor=west] at (5.05,0) {in $\widehat{\Gamma}$};
  \end{tikzpicture}
  \caption{The segment in $G$ gives one edge in
    $\widehat{\Gamma}$. Its middle rung is part of the
    segment, not a vertex on this auxiliary edge.}
  \label{fig:segment-aux-edge}
\end{figure}

%% file: lower.tex
\section{Lower Bounds}
\label{sec:lower}

We prove that constructing a DFS tree in a single pass over a turnstile stream requires $\Omega(n^2)$ bits, even for randomized algorithms with sufficiently small constant error.

\begin{theorem}
Every randomized single-pass algorithm that outputs a DFS tree of the final graph in a turnstile stream with probability at least $399/400$ on every valid input requires $\Omega(n^2)$ bits of space, even when the graph stays simple throughout the stream and is connected at the end.
\end{theorem}

\begin{proof}
Suppose we have a single-pass turnstile algorithm that outputs a DFS tree with probability at least $399/400$. We use it to approximate minimum vertex cover in a single pass.

Let $G$ be the final graph of the vertex-cover input stream on $n$ vertices, and let $\tau(G)$ denote its minimum vertex cover size. To ensure that the DFS algorithm receives a connected final graph, we add a new vertex $z$. We first feed the algorithm the $n$ edges joining $z$ to the original vertices, then forward the input updates unchanged. Let $G^+$ be the resulting final graph. Adding $z$ to a minimum vertex cover of $G$ gives a vertex cover of $G^+$, so $\tau(G^+)\le \tau(G)+1$.

Suppose the algorithm returns a valid DFS tree of $G^+$. Let $I$ be its set of internal vertices. As noted by \cite{Savage82}, $I$ covers every edge of $G^+$: one endpoint is an ancestor of the other and is therefore internal. Moreover, if $C$ is a minimum vertex cover of $G^+$, then each vertex of $I\setminus C$ has a child in $C$. Distinct parents have distinct children, so $|I\setminus C|\le |C|$ and hence $|I|\le 2\tau(G^+)$.

We return $I\setminus\{z\}$, which still covers every edge of $G$. If $G$ has at least one edge, then $\tau(G)\ge 1$, and
\[
  |I\setminus\{z\}|\le 2\tau(G^+)\le 2(\tau(G)+1)\le 4\tau(G).
\]
If $G$ has no edges, we return the empty set. We detect this case by maintaining the edge count during the pass.

For any fixed constant $c\ge 1$, a randomized single-pass algorithm that returns a $c$-approximate minimum vertex cover with probability at least $399/400$ on every turnstile stream requires $\Omega(n^2)$ bits of space~\cite[Corollary~12]{DarkK20}. Our reduction achieves this guarantee with $c=4$ using only $O(n\log n)$ bits in addition to the space of the DFS algorithm. Since the DFS algorithm runs on $G^+$, which has $n+1$ vertices, it must use $\Omega(n^2)$ bits in the worst case.
\end{proof}